\documentclass[conference]{IEEEtran}

\usepackage{cite}
\usepackage{graphicx}
\usepackage{booktabs}
\usepackage{amsmath}
\usepackage{url}
\usepackage{microtype}
\usepackage{newtxtext,newtxmath}

\graphicspath{{figures/}}

\title{Do Vowels Last Longer in Older Speakers? A Cross-Sectional Study Across Languages}

\author{
  \IEEEauthorblockN{
    Arabi Rahman Rafi\IEEEauthorrefmark{4},
    Samuel Kim\IEEEauthorrefmark{2},
    Oghenemaro Imieye\IEEEauthorrefmark{2},
    Yunting Yin\IEEEauthorrefmark{4}
  }
  \IEEEauthorblockA{
    \IEEEauthorrefmark{2}Earlham College, Richmond, IN, USA\\
    \IEEEauthorrefmark{4}Eastern Michigan University, Ypsilanti, MI, USA
  }
  \IEEEauthorblockA{
    arafi@emich.edu, skim24@earlham.edu,
    ooimieye23@earlham.edu, yyin@emich.edu
  }
}

\begin{document}
\maketitle

\begin{abstract}
Prior studies on age group differences in speech timing comes from small-scale analysis of individual languages, leaving it unclear whether the same patterns appear across languages. Public multilingual speech collections make broader comparisons possible. To examine this question more broadly, we analyze speech from Japanese, English, German, French, and Spanish in the Common Voice corpus. Within each language, we compare speakers in their 20s and 50s who read the same sentences. Combining the results across languages, we estimate that vowels lasted 6.36\% longer in the 50s group. When we examined all age groups and gave each speaker equal weight, vowel duration showed an upward trend from the teens through the 50s in Japanese and German. We use Bournemouth Forced Aligner (BFA) and Montreal Forced Aligner (MFA) to match a written sentence to its recording and mark where each speech sound begins and ends. Vowels are significantly longer in the 50s group than in the 20s group in four languages when measured with BFA and in Japanese alone when measured with MFA. Our results point to longer vowels in middle adulthood than in early adulthood and provide a reference point for comparing age group differences in vowel duration across languages and speaking styles.
\end{abstract}


\section{Introduction}

As people age, changes in breathing, vocal fold vibration, and movements of the tongue and jaw may affect how they produce sounds. Measuring how long vowels last helps us understand which part of speech timing differs across age groups. Vowel duration also depends on speaking pace and on how a language uses timing to distinguish sounds and words. Previous studies found that vowels tended to last longer at older ages among New Zealand English speakers aged 65-90~\cite{fletcher2015duration} and among 37 French speakers aged 25-90 who read sentences aloud~\cite{hermes2023vowel}. Because the two studies examined different age ranges and used different reading materials, their findings are difficult to compare directly. A multilingual speech collection lets us use the same analysis across languages to ask how consistently this pattern appears and how large the age group differences are.

In this work, we use Common Voice~\cite{ardila2020commonvoice}, a collection of recordings in which volunteers read short sentences aloud and other contributors check whether each recording matches the written sentence. Volunteers record in many languages and can report their age group. This allows us to compare vowel duration across age groups within each language and then compare the patterns across languages. Since recording conditions and demographic details vary in this courpus~\cite{mozillaCVdata}, we use forced alignment methods to match the written sentence to the audio and estimates where each speech sound begins and ends~\cite{bfa2026, mcauliffe2017mfa}. 

This study asks whether the duration of monophthongs, or vowels with a relatively steady sound, differs across age groups from the teens through the 50s. Within each language, we compare each age group with speakers in their 20s who read the same sentences. We account for which vowel was spoken, the speaker's reported gender, as well as the number of vowels spoken per second. We also examine how vowel duration varies across the full set of age groups. Our comparisons describe differences among people recorded at different ages.

To see whether age differences are specific to vowels, we compare vowel and consonant durations in the same recordings. We also examine whether the pattern depends on a vowel's position in a word or sentence and whether the alignment tool labels the vowel as long. We check how consistently the pattern appears when we use a second alignment tool and when we repeat the analysis with groups balanced by age and gender. Finally, we test whether adding vowel timing to a pretrained multilingual speech model improves age group predictions for speakers excluded from training. The analysis code is available at \url{https://github.com/AcaiLab/Vowel}. Section~\ref{sec:literature} reviews prior work on vocal aging, vowel measurement, and age prediction. Section~\ref{datamethods} describes the data and methods. Section~\ref{results} presents the results, Section~\ref{conclusion} discusses their interpretation and limitations, and summarizes the main findings.

\section{Literature Review}
\label{sec:literature}

Age differences in speech depend partly on what speakers are asked to do. Sch{\"o}tz reviewed evidence that pitch and speaking rate can give different cues to age in read and spontaneous speech~\cite{schotz2007acoustic}. Reubold and colleagues followed two speakers over 50 years. Pitch and the first formant, the lowest resonance of the vocal tract, fell together for one speaker but fell and then rose for the other~\cite{reubold2010vocal}. Tykalova and colleagues examined vowel timing in 100 Czech adults aged 20--90 who read the same passage. Older speakers produced longer vowels~\cite{tykalova2021effect}. This leaves open whether vowels lengthen more than other sounds in the same recordings.

Vowel duration depends on where the vowel begins and ends. For vowels flanked by consonants, Adi and colleagues trained a model whose duration estimates agreed more closely with hand measurements than those of the forced aligner they tested~\cite{adi2016automatic}. Watson and colleagues found that estimates of vowel quality differences between younger and older New Zealand English speakers varied with the choice of aligner and formant tracker~\cite{watson2024impact}. Chodroff and colleagues audited phonetic alignments across 95 languages for the VoxAngeles corpus~\cite{chodroff2024phonetic}, while Kelley used variation among ten models to quantify uncertainty about boundary placement~\cite{kelley2026gradient}. BFA evaluates boundary accuracy against hand labels~\cite{bfaEval2026}. Our two-aligner comparison asks how much tool choice affects the estimated age difference in vowel duration.

Common Voice was developed for multilingual speech recognition~\cite{ardila2020commonvoice}. Kwasny and Hemmerling later used it to train models for age and gender prediction and evaluated them on a separate corpus, TIMIT~\cite{kwasny2020joint,kwasny2021gender}. S\'anchez-Hevia and colleagues classified age groups directly from English Common Voice recordings using convolutional networks~\cite{sanchezhevia2022age}. We ask what vowel timing adds to predictions made from a pretrained speech representation.

\section{Data and Methods}
\label{datamethods}

\subsection{Corpus and sample}

We used Common Voice v27 recordings in Japanese (ja), English (en), German (de), French (fr), and Spanish (es)~\cite{ardila2020commonvoice,mozillaCVdata}. We retained validated clips with a speaker identifier and a self-reported age group. The available age labels were Teens, 20s, 30s, 40s, and 50s. If recordings linked to the same speaker ID listed more than one age group, we excluded all recordings from that speaker.

To keep the analysis manageable while including all five age groups, we selected up to 500 speakers per age group in each language. For speakers in their 20s, who served as the comparison group, we selected up to 1,500 per language. We used up to 10 recordings per speaker, each of a different sentence. We applied a fixed selection rule so that repeating the process on the same data would yield the same sample. Each speaker ID appeared in only one language sample. We grouped self-reported gender labels as female/feminine, male/masculine, or another self-report. We recorded missing labels as ``not reported" and differing labels for the same speaker ID as ``conflicting."

Of the 131,023 recordings we selected, the Montreal Forced Aligner (MFA)~\cite{mcauliffe2017mfa} marked the start and end of speech sounds in 109,073 (83.25\%). We used these boundaries to measure the duration of 1,738,958 individual monophthongs. Table~\ref{tab:corpus} shows how many recordings we selected and aligned for each language and how many vowels we measured.

\begin{table}[t]
\caption{Selected sample and aligned vowel tokens by language.}
\label{tab:corpus}
\centering
\scriptsize
\begin{tabular}{lrrrr}
\toprule
Language & Selected & Matched & Coverage & Vowels \\
\midrule
Japanese & 23,464 & 19,888 & 84.8\% & 378,058 \\
English  & 26,592 & 21,826 & 82.1\% & 301,670 \\
German   & 30,236 & 24,888 & 82.3\% & 397,828 \\
French   & 27,830 & 24,248 & 87.1\% & 327,940 \\
Spanish  & 22,901 & 18,223 & 79.6\% & 333,462 \\
\midrule
Total & 131,023 & 109,073 & 83.25\% & 1,738,958 \\
\bottomrule
\end{tabular}
\end{table}

\subsection{Alignment and acoustic measures}

Each recording is converted to a single audio channel sampled at 16 kHz. We then use the Montreal Forced Aligner (MFA), with a pretrained acoustic model and pronunciation dictionary for each language, to match the recording to its transcript and mark where each speech sound began and ended~\cite{mcauliffe2017mfa}. We keep sounds that MFA identified as monophthongs in that language and whose end time was later than their start time. We measure each vowel's duration by subtracting its start time from its end time. To estimate speaking pace, we divide the number of vowel nuclei identified in each recording by its full duration in seconds, including pauses. We refer to this measure as the gross vowel rate.

We also recorded each vowel's length label and position. We classified a vowel as length-marked if its MFA label contained the International Phonetic Alphabet symbol for a long or half-long sound. All other retained vowels were classified as unmarked. This distinction reflects how MFA labels vowels in each language, and the linguistic meaning of a length mark can differ across languages.

To determine position, we assign each vowel to the word that contains its midpoint in the recording. Within words containing more than one vowel, we compare the first and last vowels. We exclude single vowel words from this comparison because their only vowel occupies both positions. To identify the final vowel of the utterance, we took the last vowel in the last nonempty word.

\subsection{Age group comparisons}

Within each language, we compare each age group with speakers in their 20s using only sentences read by both groups. We model og vowel duration, adjusting for vowel identity, reported gender, and standardized gross vowel rate. We center the model variables within each sentence to account for differences in the text. We report how much longer or shorter vowels were in each age group compared with speakers in their 20s, expressed as a percentage. Each estimate has a 95\% confidence interval showing its uncertainty. To calculate that interval, we treat vowel measurements from the same speaker as related and apply a correction to avoid understating uncertainty when the number of speakers was small.

We apply the Benjamini--Hochberg procedure to control the false discovery rate across all language-specific age comparisons~\cite{benjamini1995}. For each age comparison, we combine the language estimates using a DerSimonian--Laird random-effects model, which allows the underlying age
difference to vary across languages~\cite{dersimonian1986}. We use the modified Hartung--Knapp method to calculate a 95\% confidence interval and a $p$-value for each combined estimate~\cite{rover2015}.

To assess sensitivity to boundary errors, we repeat the 50s-versus-20s comparison after shifting each vowel's start and end times independently. We draw shifts uniformly from \(-10\) to \(+10\) ms or from \(-20\) to \(+20\) ms, with 25 repetitions per range. To simulate systematic errors, we also shorten vowels in the 50s group and lengthen vowels in the 20s group by 5, 10, or 20 ms. We also repeat the age comparisons with equal weight per speaker, weights inversely proportional to alignment coverage, and both adjustments together. For exploratory analyses of gender, vowel length labels, and vowel position, we corrected for multiple comparisons within each set of tests.

\subsection{Comparing two aligners}
We test whether the estimated age difference in vowel duration depends on which tool marked the vowel boundaries. Within each language, we pair a speaker in their 20s with a speaker in their 50s who read the same sentence and reported the same gender. We use a fixed selection rule to choose up to 40 pairs in each of two reported gender categories (female/feminine and male/masculine). Both recordings in each pair already had an MFA alignment. We then used Bournemouth Forced Aligner (BFA) v2.1 to align the same recordings to the same transcripts. The final analysis included 31--73 pairs per language. For each aligner, we calculate the mean log duration of the monophthongs in each recording. Within each pair, we subtract the value for the speaker in their 20s from the value for the speaker in their 50s. If several pairs read the same sentence, we average their differences to obtain one estimate per sentence. We also compare the two aligners directly by calculating how much their estimates of the age difference differ for the same sentence.

\subsection{Trends across age groups}
We examine whether vowel duration follows a straight or curved trend from the teens through the 50s. We rank the five age groups from 0 to 4, and include sentences read by at least three age groups and give each speaker equal total weight. The models account for sentence, vowel identity, reported gender, and gross vowel rate. We cluster standard errors by speaker and apply a false discovery rate correction across languages for the linear and quadratic trend tests.

To check whether the trends were sensitive to the mix of speakers, we repeat the analysis 50 times with equal numbers of speakers in each age group and in each of two reported gender categories (female/feminine and male/masculine). Within each draw, we sample without replacement and require 10 to 60 speakers per age and gender combination. Each combination contributes 20 speakers in Japanese, 17 in English, and 11 in German. The smallest groups in French and Spanish have only 7 and 9 speakers, respectively, so we omit those languages from this analysis. We use the variation across draws to describe how stable the estimated trends are.

\subsection{Predicting speaker age groups}
We test whether vowel timing can help predict which of the five age groups a speaker belongs to. We summarize each speaker's recordings in one set of features and used multinomial logistic regression with balanced class weights. We first use reported gender and gross vowel rate, then add pitch and voicing measures from up to two clips per speaker: log median $F_0$, log $F_0$ interquartile range, and the fraction of each clip that was voiced. Finally, we add overall vowel duration summaries and mean durations for individual vowel sounds. We compare these models using stratified five-fold cross-validation repeated with five different splits.

We also tested whether vowel timing adds information beyond the pretrained multilingual speech model XLS-R~\cite{babu2022xlsr}. We use a fixed rule to select one clip per speaker and includ up to 300 speakers per age group in each language. We keep the XLS-R parameters fixed and average its final layer output over time to obtain 1,024 features per speaker. We compare four feature sets: reported gender alone, gender with vowel timing, gender with XLS-R, and all three together. We used five-fold cross validation repeated with three different splits. In both experiments, we use only the training data to calculate the medians for filling missing values and to standardize the features. We report balanced accuracy, macro-F1, and the mean number of age group steps between the predicted and reported groups. These scores describe performance on held-out speakers.

\subsection{Comparing vowel and consonant duration}
We test whether the age difference in duration is larger for vowels than for consonants. We use recordings selected for the aligner comparison, pairing a speaker in their 50s with a speaker in their 20s who reported the same gender and read the same sentence. In each recording, we use MFA boundaries to measure both vowels and consonants. We take the logarithm of each sound's duration and calculate two averages per recording, one for monophthongs and one for consonants. For the consonant average, we exclude silence and intervals with zero or negative duration. Within each pair, we subtract the younger speaker's average from the older speaker's average, separately for vowels and consonants. When several pairs read the same sentence, we average their differences so that each sentence counted equally. We then compare the vowel and consonant age differences using $100[\exp(\Delta_V-\Delta_C)-1]$, where $\Delta_V$ and $\Delta_C$ are the respective differences on the log duration scale. A value of zero means that vowels and consonants show the same proportional age difference. A positive value means that the 50s-to-20s duration ratio was larger for vowels. We calculate 95\% confidence intervals by resampling sentences 4,000 times, keeping all pairs for each sentence together. Within each language, we used a one-sample $t$ test to assess whether the average vowel and consonant contrast across sentences differs from zero. We apply the Benjamini--Hochberg correction across the five language tests to control the false discovery rate.

\begin{figure*}[t]
\centering
\includegraphics[width=0.88\textwidth]{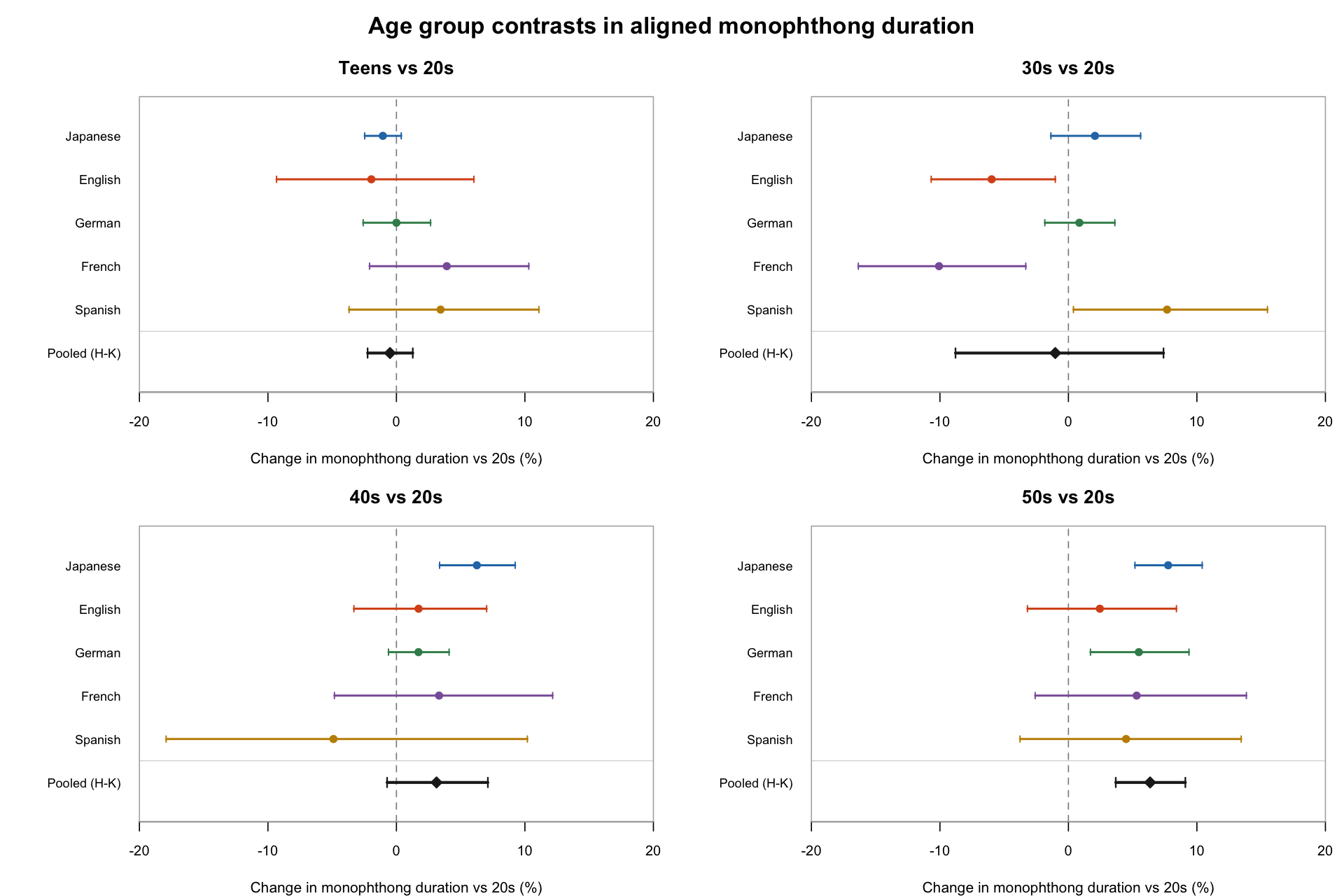}
\caption{Percent differences in monophthong duration relative to speakers in their 20s.}
\label{fig:age}
\end{figure*}

\section{Results}
\label{results}

\subsection{Age group differences in vowel duration}

Combining results across all five languages, we estimate that vowels were 6.36\% longer for speakers in their 50s than for those in their 20s (modified Hartung--Knapp 95\% confidence interval: 3.69\% to 9.10\%, $p=0.00255$). All five language estimates pointed to longer vowels in the 50s group. Although the estimated differences vary in size, that variation was consistent with sampling uncertainty ($I^2=0\%$). When we test each language separately and correct for multiple comparisons across languages and age groups, the difference was statistically significant in Japanese and German, as shown in Table~\ref{tab:50s}. For speakers in their 40s, we estimate that vowels are 3.12\% longer than for those in their 20s. The 95\% confidence interval ranges from 0.73\% shorter to 7.12\% longer. For the 30s group, the estimated difference from the 20s group varies substantially across languages ($I^2=80\%$). Figure~\ref{fig:age} shows the estimates for each age group and language.

\begin{table}[t]
\caption{Estimated percentage difference in vowel duration for speakers in their 50s relative to those in their 20s by language. The $q$ values are $p$-values adjusted across all language and age group comparisons to control the false discovery rate (FDR).}
\label{tab:50s}
\centering
\scriptsize
\begin{tabular}{lrrr}
\toprule
Language & Change (95\% CI) & FDR $q$ & \shortstack{Speakers\\(20s/50s)} \\
\midrule
Japanese & +7.76\% [5.18, 10.41] & $6.4\times10^{-8}$ & 274/140 \\
English  & +2.44\% [$-3.19$, 8.40] & .574 & 368/192 \\
German   & +5.48\% [1.72, 9.38] & .021 & 425/191 \\
French   & +5.31\% [$-2.59$, 13.85] & .410 & 200/80 \\
Spanish  & +4.49\% [$-3.76$, 13.45] & .490 & 197/55 \\
\bottomrule
\end{tabular}
\end{table}

\subsection{Sensitivity to measurement and sampling}
Our main analysis estimates that vowels are 6.36\% longer in the 50s group than in the 20s group across languages. This difference remains positive and statistically significant in all 25 repetitions at each level of random boundary shift. For shifts of up to 10~ms, the median estimate is 6.35\%, with a 5th--95th percentile range of 6.04\% to 6.59\% across repetitions. For shifts of up to 20~ms, the median was 6.43\%, with a range from the 5th to the 95th percentile of 5.68\% to 7.06\%. The estimate also stays close to 6\% when we give each speaker equal weight (6.04\%), give more weight to groups with lower alignment coverage (6.34\%), or apply both adjustments (6.01\%).

The result is more sensitive to errors that consistently shifted the two age groups in opposite directions. In one simulation, we shorten every vowel in the 50s group by 5~ms and lengthen every vowel in the 20s group by 5~ms. The 50s group then had shorter estimated vowels in all five languages, with statistically significant differences in Japanese, English, and German. When we increase the shift to 10~ms per group, the reversal is significant in all five languages. 

\begin{table*}[t]
\caption{BFA and MFA estimates of how much longer or shorter vowels were in the 50s group than in the 20s group. BFA--MFA column gives the percent difference between the two age group ratios, relative to MFA. Bold marks results with $q<.05$ after false discovery rate correction across languages within each comparison.}
\label{tab:deepaligner}
\centering
\scriptsize
\setlength{\tabcolsep}{2.6pt}
\begin{tabular}{lccccccc}
\toprule
Language & Pairs & BFA estimate [95\% CI] & $q$ & MFA estimate [95\% CI] & $q$ & BFA--MFA [95\% CI] & $q$ \\
\midrule
Japanese & 73 & $\boldsymbol{+7.2\,[+1.1,+13.6]}$ & \textbf{.032} & $\boldsymbol{+14.5\,[+7.8,+22.0]}$ & $\boldsymbol{<.001}$ & $-6.4$ [$-10.9,-1.7$] & .060 \\
English  & 73 & $\boldsymbol{+10.5\,[+2.0,+20.7]}$ & \textbf{.032} & $+4.3$ [$-4.7,+13.3$] & .452 & $+6.0$ [$-2.4,+16.2$] & .337 \\
German   & 60 & $\boldsymbol{+9.1\,[+1.4,+16.8]}$ & \textbf{.032} & $+7.3$ [$+0.3,+14.9$] & .108 & $+1.7$ [$-3.1,+6.6$] & .483 \\
French   & 48 & $\boldsymbol{+19.7\,[+5.7,+37.2]}$ & \textbf{.032} & $+5.1$ [$-2.0,+12.9$] & .312 & $+13.9$ [$+1.9,+31.2$] & .147 \\
Spanish  & 31 & $+2.4$ [$-15.3,+22.2$] & .808 & $-3.1$ [$-12.8,+7.9$] & .564 & $+5.7$ [$-8.4,+22.9$] & .483 \\
\bottomrule
\end{tabular}
\end{table*}

\begin{table*}[t]
\caption{Percent differences in vowel and consonant duration for speakers in their 50s relative to those in their 20s, matched by sentence and reported gender. A positive contrast means the 50s-to-20s duration ratio was higher for vowels than for consonants. }
\label{tab:vowelconsonant}
\centering
\scriptsize
\setlength{\tabcolsep}{3pt}
\begin{tabular}{lcrrrr}
\toprule
Language & \shortstack{Pairs /\\ prompts} & \shortstack{Vowel change\\(95\% CI)} & \shortstack{Consonant change\\(95\% CI)} & \shortstack{Vowel-specific contrast\\(95\% CI)} & FDR $q$ \\
\midrule
Japanese & 73/72 & $+14.5\,[+7.8,+22.0]$ & $+9.1\,[+1.7,+17.8]$ & $+5.0\,[-2.6,+12.3]$ & .398 \\
English  & 73/70 & $+4.3\,[-4.7,+13.3]$ & $-5.3\,[-16.4,+5.2]$ & $+10.1\,[-5.5,+29.1]$ & .398 \\
German   & 60/59 & $+7.3\,[+0.3,+14.9]$ & $+6.6\,[-2.2,+18.5]$ & $+0.6\,[-10.2,+11.1]$ & .910 \\
French   & 51/41 & $+7.3\,[-0.6,+16.3]$ & $-1.6\,[-8.7,+6.1]$ & $+9.0\,[+0.5,+18.5]$ & .209 \\
Spanish  & 29/21 & $-4.6\,[-14.0,+6.1]$ & $-2.2\,[-23.3,+23.5]$ & $-2.4\,[-23.0,+24.8]$ & .910 \\
\bottomrule
\end{tabular}
\end{table*}

\subsection{Aligner comparison}

We compare BFA and MFA on the same recordings, using 31--73 pairs of speakers per language. Each pair includes one speaker in their 20s and one in their 50s. BFA estimates longer vowels in the 50s group in all five languages. After correction for multiple comparisons, the age difference is statistically significant in Japanese, English, German, and French. With MFA, the age difference is significant only in Japanese. For Spanish, MFA estimated slightly shorter vowels in the 50s group, as shown in Table~\ref{tab:deepaligner}. The two tools differ most in their estimates for French and Japanese. For French, BFA estimates that vowels are 19.7\% longer in the 50s group, compared with 5.1\% for MFA. For Japanese, BFA gives the smaller estimate of 7.2\% compared with 14.5\% for MFA.

\subsection{Vowel and consonant duration across age groups}

We compare vowels and consonants in the same recordings to see whether the age group difference is larger for vowels, shown in Table~\ref{tab:vowelconsonant}. In Japanese, speakers in their 50s produce vowels that are 14.5\% longer and consonants that are 9.1\% longer than those of speakers in their 20s. The 50s-to-20s duration ratio is therefore 5.0\% higher for vowels than for consonants. In German, the two age groups differ by nearly the same amount for vowels (7.3\%) and consonants (6.6\%). In French, the duration ratio is 9.0\% higher for vowels than for consonants.

\subsection{Age group trends}
When each speaker counted equally, Japanese and German show an overall trend toward longer vowels in older age groups. From the teens through the 50s, the estimated increase per age group step averages to 1.86\% in Japanese and 1.36\% in German. Both trends remain significant after correction for multiple comparisons (Japanese $q=.0037$, German $q=.0058$).

The Japanese trend is the most consistent when we repeat the analysis with equal numbers of speakers in each age and gender group. It remains positive in all 50 samples, compared with 29 of 50 for German. The English trend is positive in 40 of 50 samples. These counts show how often the trend keeps the same direction when the speakers included in the analysis change.

\begin{table}[t]
\caption{Age-by-position interactions for the 50s-versus-20s contrast. Phrase-final estimates are additional change relative to nonfinal vowels (\%).}
\label{tab:position}
\centering
\scriptsize
\begin{tabular}{lrrr}
\toprule
Language & Phrase-final (95\% CI) & $q$ & Word-position $q$ \\
\midrule
Japanese & $+4.5$ [$-6.4,+16.7$] & .536 & .799 \\
English  & $+9.9$ [$-2.6,+24.0$] & .222 & .324 \\
German   & $+1.6$ [$-6.0,+9.8$] & .690 & .854 \\
French   & $+8.4$ [$-0.4,+17.9$] & .222 & .799 \\
Spanish  & $+8.2$ [$-2.4,+19.9$] & .222 & .274 \\
\bottomrule
\end{tabular}
\end{table}

\subsection{Age differences by vowel position and length label}

Across all five languages, the estimated difference in vowel duration between speakers in their 50s and 20s is larger at the end of a phrase than earlier in the phrase, as shown in Table~\ref{tab:position}. In Japanese, speakers in their 50s produce unmarked vowels that are an estimated 7.37\% longer than those of speakers in their 20s. For vowels that MFA marks as long or half-long, the estimated 50s-to-20s duration ratio is 5.04\% higher than for unmarked vowels. 

\subsection{Acoustic and XLS-R features in age group prediction}
We measure prediction performance using balanced accuracy. Adding pitch and voicing measures to a model that uses reported gender and speaking rate increases balanced accuracy in all five languages. Adding vowel timing to that model increases scores further in four of the five languages. In a separate experiment, adding vowel timing to a model that uses only reported gender increases balanced accuracy by 1.8--4.8 percentage points across languages. A model that combines reported gender with features from XLS-R, a pretrained multilingual speech model, achieves 32.1--34.0\% balanced accuracy, compared with 20\% expected by chance. Adding vowel timing to this model changes its score by $-0.7$ to $+0.1$ percentage points, as shown in Table~\ref{tab:prediction}. Vowel timing thus helps simpler models predict age group but offers little additional value once XLS-R features are included.

\begin{table}[t]
\caption{Age group prediction accuracy on held-out speakers, averaged equally across age groups.}
\label{tab:prediction}
\centering
\scriptsize
\setlength{\tabcolsep}{2.5pt}
\begin{tabular}{lrrcc}
\toprule
Language & $N_{\mathrm{XLS-R}}$ & Pitch models & XLS-R + gender & XLS-R + timing \\
\midrule
Japanese & 1,242 & .262 / \textbf{.292} & \textbf{.335 (.024)} & .328 (.025) \\
English  & 1,500 & \textbf{.301} / .297 & \textbf{.336 (.029)} & .333 (.025) \\
German   & 1,500 & .274 / \textbf{.284} & \textbf{.340 (.021)} & .338 (.022) \\
French   & 1,500 & .280 / \textbf{.297} & \textbf{.321 (.024)} & \textbf{.321 (.027)} \\
Spanish  & 1,500 & .295 / \textbf{.300} & \textbf{.337 (.021)} & .333 (.024) \\
\bottomrule
\end{tabular}
\end{table}

\section{Conclusion}
\label{conclusion}

Across five languages in Common Voice v27, we compare speakers in their 20s and 50s who read the same sentences. Combining the language estimates, vowels are 6.36\% longer on average in the 50s group. Japanese shows the clearest pattern across the full age range, where vowel duration tends to increase from the teens through the 50s, and the trend stays positive in all samples balanced by age and gender. German also shows an upward trend in the full sample. The size of the age difference depends partly on how vowel boundaries are measured. After correction for multiple comparisons, BFA finds longer vowels in the 50s group in four languages, and MFA finds a significant difference in Japanese alone.

The timing difference extends beyond vowels. In Japanese and German, both vowels and consonants tend to last longer in the 50s group. We also finds that age difference does not depend on a vowel's position. Vowel timing also improves age group prediction when added to simple models with reported gender.

Our work lays the foundation for studying how vowel timing varies with age across languages. It provides a common way to measure vowel duration and a reference point from speakers in their teens through their 50s who read aloud. Future studies can use this approach to follow the same speakers over time and test whether the patterns we observe in read speech also appear in everyday conversation.

\end{document}